\documentclass[twocolumn]{article} %

\usepackage[square,numbers,sort&compress,comma]{natbib}

\usepackage{amsmath}
\usepackage{amssymb}
\usepackage{caption}
\usepackage{graphicx}
\usepackage[percent]{overpic}
\usepackage{latexsym}
\usepackage{times}

\usepackage[hidelinks]{hyperref}
\usepackage{placeins}
\usepackage{float}
\usepackage{xcolor}
\usepackage{multirow}
\topmargin - 12pt %
\renewenvironment{abstract}%
              {%
               \small%
               {\bfseries \abstractname}%
               \par%
               \vspace{10pt}%
              }%

\renewcommand\abstractname{Abstract}

\newcommand{\nomenclature}%
              [1]%
              {%
               \bgroup%
               \flushleft%
               \small\bf%
               #1%
               \par%
               \egroup%
              }%

\renewcommand{\section}%
              [1]%
              {%
               \bgroup%
               \flushleft%
               \small\bf%
               \refstepcounter{section}%
               \thesection. #1%
               \par%
               \egroup%
              }%

\renewcommand{\subsection}%
              [1]%
              {%
               \bgroup%
               \flushleft%
               \small\em%
               \refstepcounter{subsection}%
               \thesection.%
               \arabic{subsection}. #1%
               \par%
               \egroup%
              }%

\renewcommand{\subsubsection}%
              [1]%
              {%
               \bgroup%
               \flushleft%
               \small\em%
               \refstepcounter{subsubsection}%
               \thesection.%
               \arabic{subsection}.%
               \arabic{subsubsection}. #1%
               \par%
               \egroup%
              }%

  \newcommand{\acknowledgement}%
              [1]%
              {%
               \bgroup%
               \flushleft%
               \small\bf%
               #1%
               \par%
               \egroup%
              }%

  \newcommand{\sectionbib}%
              [1]%
              {%
               \bgroup%
               \flushleft%
               \small\bf%
               #1%
               \par%
               \egroup%
              }%

\usepackage{microtype}
\usepackage{mathtools}
\usepackage{booktabs}
\usepackage{xcolor}

\begin{document}
\frenchspacing

\small
\baselineskip 10pt

\setcounter{page}{1}
\title{\LARGE \bf Deep learning for continuous lead-time prediction of thermoacoustic instabilities in an annular combustor}

\author{{\large Géraud Ponchet de Langlade$^{a}$, Mustafa A. Mohamad$^{a,*}$}\\[10pt]
        {\footnotesize \em $^{a}$Department of Mechanical and Manufacturing Engineering, University of Calgary, Calgary, T2N 1N4, AB, Canada}\\[-5pt]}

\date{}  %

\twocolumn[\begin{@twocolumnfalse}
\maketitle
\rule{\textwidth}{0.5pt}
\vspace{-5pt}

\begin{abstract} %
This paper introduces a deep-learning approach for forecasting thermoacoustic instability (TAI) onset as a continuous lead-time regression problem from raw pressure signals. Rather than detecting instability or predicting its occurrence at a fixed future horizon, the proposed framework estimates the remaining time-to-onset directly from short windows of multi-sensor pressure data. The models are trained on synthetic trajectories generated by a stochastic reduced-order model of an annular combustor and are evaluated zero-shot on experimental ramp data using three pressure sensor channels. Two sequence models are considered under the same protocol: a transformer and a long short-term memory (LSTM) network. Training and evaluation are performed on the final $2~\mathrm{s}$ before onset. Quantitative evaluation on 13 experimental ramps shows that deep sequential models trained exclusively on synthetic annular reduced-order trajectories retain predictive value under zero-shot transfer to experimental combustor data. These results indicate that pre-onset structure learned from ROM-generated signals generalizes   to   experimental systems and supports ROM-based training as a viable route toward continuous  lead-time forecasting of thermoacoustic instability.
\end{abstract}

\vspace{10pt}

{\bf Novelty and significance statement}

\vspace{10pt}
We formulate thermoacoustic instability (TAI) forecasting as a continuous lead-time regression problem and demonstrate zero-shot synthetic-to-experiment transfer under a matched three-sensor measurement configuration in an annular combustor. A model trained exclusively on synthetic pressure signals generated by a reduced-order stochastic instability model is shown to predict TAI onset lead time in unseen experimental data without retraining. The comparison between transformer and LSTM models under a common  training and validation protocol further shows that transferable pre-onset structure can be learned from   synthetic data, with model ranking depending on lead time and ramp duration. The results establish a transferable baseline for continuous pre-onset time prediction of TAI.

\vspace{5pt}
\parbox{1.0\textwidth}{\footnotesize {\em Keywords:} thermoacoustic instability forecasting; early warning system;   deep learning; transformer; transfer learning
}
\rule{\textwidth}{0.5pt}
{\footnotesize *Corresponding author.\hfill Published in \emph{Proc. Combust. Inst.} 42 (2026) 106547. \href{https://doi.org/10.1016/j.proci.2026.106547}{doi:10.1016/j.proci.2026.106547}}
\vspace{5pt}
\end{@twocolumnfalse}]

\section{Introduction\label{sec:introduction}} \addvspace{10pt}

Driven by emissions constraints, the gas turbine industry has increasingly adopted  lean low-NO$_x$ combustors over the last few decades. These systems are particularly prone to thermoacoustic instability, which arises from the coupling between unsteady heat release and pressure fluctuations~\cite{lieuwen2005combustioninstabilities}. The resulting oscillations can produce large pressure amplitudes and damaging structural vibrations, while increasing the risk of adverse combustion events such as flashback, blow-off, and localized hot spots~\cite{annurevMorgans}. These effects accelerate fatigue, cracking, and wear, thereby reducing component life and increasing operational risk.

Early-warning studies have shown that thermoacoustic transitions leave  detectable statistical signatures in pressure signals~\cite{gopalakrishnan2016ews, Nair_Sujith_2014, LEE2022110517}. More recent data-driven studies have used handcrafted features, recurrence-based indicators~\cite{agarwal2025}, and learned representations to detect impending instability or   forecast its occurrence over a prescribed future horizon~\cite{reccurence, CELLIER2021111558, sengupta2021forecasting}. This line of work shows that pre-onset measurements contain exploitable information, but most existing formulations still answer a classification-style question: whether instability is present, imminent within a fixed horizon, or associated with a given operating condition. The continuously varying time remaining before onset has received far less attention as a direct prediction target, even though it provides a continuous measure of proximity to instability that can later be  thresholded into discrete alarm logic if required.

A key constraint for model training is data availability. Experimental datasets containing repeated instability transitions under diverse transient conditions are limited. Reduced-order models (ROMs) therefore provide a practical route for generating large numbers of physically plausible pre-onset trajectories. In the present work, the ROM is deliberately not used as a calibrated replica of the experimental rig; instead, it is used to generate diverse, physically consistent  annular trajectories so that the model can learn   pre-onset structure that transfers beyond the simulator, rather than reproduce a specific experiment~\cite{FAUREBEAULIEU20215943, Gaudron_Morgans_2022}.

Motivated by these   gaps, we formulate thermoacoustic forecasting as a time-to-onset regression problem from minimally processed pressure signals. Rather than building the predictor around handcrafted precursor features, we train causal sequence models directly on windows of raw multi-sensor pressure data drawn from the final two seconds before onset. This allows the model   to infer relevant temporal and spatial structure directly from the data for forecasting, including cues that may overlap with known precursors but are not restricted to them. The training data are generated using a stochastic  ROM based on low-order descriptions of azimuthal thermoacoustic dynamics in annular combustors, Stuart--Landau modeling near Hopf bifurcations, and reduced-order representations of thermoacoustic transitions under slowly varying operating conditions~\cite{PhysRevFluids.5.023201, PhysRevE.101.013102,BONCIOLINI2021396, Orchini_Rigas_Juniper_2016}.

The central question is whether patterns learned from such synthetic trajectories transfer beyond the model that generated them. To address this question, we evaluate two sequence models, a transformer and an LSTM, under a common training, validation, and testing protocol on held-out synthetic trajectories, and then assess their zero-shot transfer to independent experimental ramp trajectories from an annular combustor~\cite{INDLEKOFER2021284}.

\section{Methods and approach\label{sec:meth_appr}} \addvspace{10pt}

\subsection{Problem formulation\label{subsec:prob_form}} \addvspace{10pt}
We consider an $N$-burner annular combustor equipped with $N_s$ pressure sensors located at fixed azimuthal positions. Given a multivariate pressure time series recorded during a transient that eventually leads to TAI, $\{p_s(k)\}_{s=1}^{N_s}$, where $k$ denotes the discrete time index,  our objective is to predict the remaining number of time steps before instability onset. For each trajectory we define an onset index $k_{\mathrm{on}}$ and formulate the lead-time regression problem: at any index $k<k_{\mathrm{on}}$, we aim   to estimate the remaining time-to-onset
\begin{equation}
y(k)=k_{\mathrm{on}}-k.
\label{eq:lead_time_def}
\end{equation}
This target is an event-based lead time defined directly from the  pressure trajectory, rather than from a growth-rate-based rise time. It is observable in both the synthetic and experimental datasets and should be interpreted as a partial-information forecasting target, since a finite  observation window of pressure measurements does not uniquely determine the future onset time.

In practice, the estimator takes as input a window of length $L$ of the most recent sensor measurements, $\mathbf{p}_{k-L+1:k}\in\mathbb{R}^{L\times N_s}$, and outputs a real-valued prediction $\widehat{y}(k)$ of the target $y(k)$.

\subsection{Reduced-order stochastic model\label{subsec:ROM}} \addvspace{10pt}

To enable large-scale training across diverse trajectories, we generate synthetic trajectories using a network model that reproduces the progressive emergence of self-excited oscillations near a supercritical Hopf bifurcation~\cite{BONCIOLINI2021396}. Each burner $j$ is associated with a complex mode amplitude $B_j(t)$ which evolves according to a coupled stochastic Stuart--Landau equation:
\begin{equation}
\begin{multlined}
\frac{\mathrm{d}B_j}{\mathrm{d}t}
  =  \bigl(\mu_j(X_j)+\mathrm{i}(\omega_j-\omega_0)\bigr)B_j  \\
       - \beta_j |B_j|^{2} B_j \\
       + k_j\bigl(B_{j-1}+B_{j+1}-2B_j\bigr) + \zeta_j(t),
\end{multlined}
\label{eq:complex_amp_model}
\end{equation}
where $\mu_j(X_j)$ is the linear growth rate controlled by a slowly varying ramp variable $X_j$ (defined below). The detuning term shifts the dynamics to a rotating frame at $\omega_0$, $-\beta_j|B_j|^2B_j$ models nonlinear saturation, $k_j(B_{j-1}+B_{j+1}-2B_j)$ introduces nearest-neighbor coupling, and $\zeta_j(t)$ is additive stochastic forcing.

The stochastic forcing $\zeta_j(t)$ is modeled as a complex-valued Ornstein-Uhlenbeck (OU) process  and discretized in time  as
\begin{equation}
\zeta_j^{n+1} = \rho\,\zeta_j^{n} + \sqrt{\frac{I\,\tau\left(1-\rho^{2}\right)}{2}}\,w_{j}^{n},
\label{eq:ou_noise_discrete}
\end{equation}
where $\rho=\exp(-\Delta t/2\tau)$, $\tau$ is the noise correlation time, $I$ is the noise intensity, and $w_{j}^{n}$ are independent complex standard Gaussian random variables, modeling combustion noise and unresolved disturbances~\cite{NOIRAY2013152, Zhang_2020}.

The ramp variable $X_j$ evolves according to a drift-diffusion equation with nearest-neighbor coupling, discretized   as
\begin{multline}
X_j^{n+1} = X_j^{n} + \left(m_j^{n} + D_X\,\Delta_d X_j^{n}\right)\Delta t \\
+ \sigma_j^{n}\sqrt{\Delta t}\,\eta_j^{n},
\end{multline}
where $\eta_j^{n}\sim\mathcal{N}(0,1)$ and the discrete Laplacian is defined as
\begin{equation}
\Delta_d X_j^{n} \coloneq X_{j-1}^{n} + X_{j+1}^{n} - 2X_j^{n}.
\end{equation}

For each burner, the local drift $m_j^{n}$ and diffusion level $\sigma_j^{n}$ are modulated by the local acoustic energy $E_j^{n}=|B_j^{n}|^2$ through the following smooth switching law:
\begin{equation}
\begin{multlined}
m^{n} =  m_{\min}  + (m_{\max}-m_{\min}) \\ \times \frac{1}{2}\biggl(1 + \tanh\biggl(\frac{E^{n}-E_{m}}{\omega_{m}}\biggr)\biggr),
\end{multlined}
\label{eq:m_switch}
\end{equation}
which smoothly interpolates the drift between $m_{\text{min}}$ and $m_{\text{max}}$ as the acoustic energy $E^n$ increases (burner index omitted and $\sigma_j^{n}$ is defined analogously). The ramp variable $X_j$ represents a slowly varying control parameter (e.g.\ equivalence ratio). Its drift-diffusion dynamics capture an overall trend toward instability, intermittent fluctuations, and spatial coherence along the annulus. By conditioning the drift and diffusion amplitudes on the local acoustic energy $E_j=|B_j|^2$, the ramp dynamics become state-dependent, producing variable acceleration toward onset consistent with experimental observations~\cite{BoncioliniEbi, INDLEKOFER2021284}.

Furthermore, the growth rate $\mu_j$ is updated from $X_j$ through a piecewise-linear mapping that mimics the  transition from stable to unstable dynamics at a burner-dependent critical value $X_{c,j}$:
\begin{equation}
\mu_j(X_j)=
\begin{cases}
\mu_{0,j}\left(1-\dfrac{X_j}{X_{c,j}}\right), & X_j < X_{c,j},\\[8pt]
\mu_{\mathrm{sat},j}\,\dfrac{X_j-X_{c,j}}{X_{\max,j}-X_{c,j}}, & X_j \ge X_{c,j}.
\end{cases}
\label{eq:mu_piecewise}
\end{equation}
Here $\mu_{0,j}<0$ (stable regime) and $\mu_{\mathrm{sat},j}>0$ (unstable regime) control the rate of growth. All model parameters together with the ramp and noise parameters are randomized between trajectories and slightly perturbed across burners to increase trajectory diversity.

This construction implies that finite pressure histories  contain learnable precursors: as $X_j$ approaches $X_{c,j}$, $\mu_j(X_j)$ moves the system toward instability, increasing fluctuation variance and correlation time  $\tau_{\mathrm{corr}}\sim 1/|\mu|$. The resulting signals therefore contain partial information about distance to onset, although stochastic forcing, parameter drift, and finite-window observation make the remaining time-to-onset only partially identifiable.

\subsection{Synthetic dataset generation\label{subsec:data_generation}} \addvspace{10pt}

The state variables in Eq.~\eqref{eq:complex_amp_model} are burner-indexed complex amplitudes $B_j(t)$, whereas the predictive model is trained on pressure signals
   recorded by a finite number of sensors at equally spaced azimuthal locations.
To connect the burner-space state variables to sensor measurements, we map the burner amplitudes to a truncated azimuthal Fourier representation and reconstruct the field at sensor positions.

Let $\theta_j$ denote the angular location of burner $j$ and $\phi_s$ the angular location of sensor $s$.
We first compute modal coefficients
\begin{equation}
a_m(t) = \frac{1}{N}\sum_{j=1}^{N} B_j(t) \exp (-\mathrm{i}m\theta_j),
\label{eq:azim_coeff}
\end{equation}
for integer azimuthal wavenumbers $m$.
For the present $N=12$ burner configuration, the reconstruction in Eq.~\eqref{eq:sensor_recon} uses $m\in\{-5,-4,\dots,5,6\}$: both positive and negative wavenumbers are retained to represent counter-rotating wave components, and the Nyquist mode $m=N/2$ is included only once since $\pm N/2$ alias to the same mode on the discrete grid.

The complex oscillatory signal at sensor $s$ is then reconstructed as
\begin{equation}
\widetilde{B}_s(t) = \sum_{m} a_m(t) \exp(\mathrm{i}m\phi_s).
\label{eq:sensor_recon}
\end{equation}
The real pressure fluctuation is obtained by reintroducing the carrier frequency $\omega_0$,
\begin{equation}
p_s(t) = \Re \bigl\{ \widetilde{B}_s(t) \exp(\mathrm{i}\omega_0 t )\bigr\} + \epsilon_s(t),
\label{eq:pressure_from_B}
\end{equation}
where $\epsilon_s(t)$ denotes   additive sensor noise, which is modeled as correlated colored Gaussian noise with correlation factor $\rho_{\mathrm{sens}}=\exp(-\Delta t/\tau_{\mathrm{sens}})$ and an intensity controlled by a constant parameter.

The synthetic pressure signals, generated under randomized process, ramp, and colored sensor noise realizations, are sampled at 51.2 kHz and then decimated to 5.12 kHz using  zero-phase FIR decimation.

\subsection{Onset definition\label{subsec:onset_definition}} \addvspace{10pt}

For each simulated and experimental trajectory, we define a single onset time from the multi-sensor pressure array $p_s(t)$.
We first construct a scalar proxy for the instantaneous oscillation level as the maximum absolute pressure across sensors,
\begin{equation}
p_{\max}(t)=\max_{s\in\{1,\dots,N_s\}} | p_s(t) |.
\label{eq:pmax}
\end{equation}
We then estimate representative stable and unstable levels from high quantiles of $p_{\max}(t)$ computed over an initial and a final segment of the signal, corresponding to typical stable and unstable periods of the trajectory.
The amplitude gap $\Delta p = p_{\mathrm{unstable}}-p_{\mathrm{stable}}$ defines an adaptive threshold
\begin{equation}
p_{\mathrm{threshold}} = p_{\mathrm{stable}} + \alpha\,\Delta p,
\label{eq:pth}
\end{equation}
where $\alpha$ is a fixed fraction.
The onset is detected as the first time at which $p_{\max}(t)$ remains above $p_{\mathrm{threshold}}$ over a sliding window,
which mitigates false alarms caused by short-lived bursts. An onset sensitivity study with respect to $\alpha$ and the sliding window length is reported in Appendix~\ref{subsec:sens_stud}.

\subsection{Experimental dataset \label{subsec:exp_zero_shot}} \addvspace{10pt}
The experimental validation dataset was extracted from the $6~\mathrm{kW}$ annular-combustor ramp experiments reported in~\cite{INDLEKOFER2021284}. In the present study, we retained only the upward-ramp cases and used a total of $13$ runs: $4$ ramps with a ramp time of $5~\mathrm{s}$, $4$ ramps with a ramp time of $20~\mathrm{s}$, and $5$ ramps with a ramp time of $60~\mathrm{s}$. For each run, we used the three pressure sensors located at azimuthal positions $0^\circ$, $120^\circ$, and $240^\circ$. These sensors are located $35~\mathrm{mm}$ from the dump plane, as shown in Fig.~A1 (b) in~\cite{INDLEKOFER2021284}. As in the synthetic dataset, the instability onset in each experimental trajectory was defined using the same threshold-and-persistence criterion described in Section~\ref{subsec:onset_definition}. The evaluation was restricted to the last $2~\mathrm{s}$ before the detected onset, consistent with the time-to-onset range used during training.

The source study reports time-varying azimuthal modal dynamics in this annular combustor, including spinning, standing, and mixed states~\cite{INDLEKOFER2021284}. For the upward ramps considered here, the 1A2L mode ($f=1100$--$1150~\mathrm{Hz}$) becomes unstable and is followed by a frequency hop to the 1A3L mode ($f=1330$--$1370~\mathrm{Hz}$).

\subsection{Learning target and windowed dataset\label{subsec:target_and_windows}} \addvspace{10pt}

In Section~\ref{subsec:prob_form}, we defined the continuous lead time $y(k) = k_{\mathrm{on}}-k$ as the quantity of interest.
Let $k$ denote the time-step index and $k_{\mathrm{on}}$ the onset index determined by the automatic detector defined in Section~\ref{subsec:onset_definition}. For any window ending at index $k<k_{\mathrm{on}}$, the remaining time-to-onset in time steps is $k_{\mathrm{on}}-k$. We model the training target as the   natural logarithm of this discrete lead time,
\begin{equation}
\ell(k) = \log (k_{\mathrm{on}}-k ).
\label{eq:log_lead_time}
\end{equation}
A log target has two advantages. First, it reduces the dynamic range between windows far from onset and windows close to onset, which stabilizes optimization during training. Second, for a given absolute timing error, the error in log space is larger at shorter lead times than at longer lead times, so the loss penalizes near-onset errors more strongly, which is desirable for an early-warning setup.

Each training example consists of the grid-embedded representation $w_k$ derived from the physical sensor window $\mathbf{p}_{k-L+1:k}$:
\begin{equation}
\mathbf{w}_k = \left[p_q(k-L+1),\,\dots,\,p_q(k)\right]_{q=1}^{N_a}\in\mathbb{R}^{L\times N_a},
\label{eq:window_def}
\end{equation}
paired with the scalar label $\ell(k)$. Here, $q=1,\ldots, N_a$ denotes the position index on the fixed annular input grid, and $N_a=12$ is the grid size. This $12$-position geometry allows the models to learn spatial structure beyond the three equally spaced sensors used experimentally, while keeping the synthetic training setup compatible with the experimental configuration. Accordingly, the input-grid size was chosen as a multiple of three so that the experimental sensor arrangement could be embedded consistently in the training geometry.

Training examples contain a variable number of active sensor channels, from $1$ to $3$, which also enables later analysis of how sensor deprivation affects predictive performance. Active channels are placed on the annular grid according to their azimuthal positions, while channels corresponding to unavailable sensors are zero-filled. A binary sensor-availability mask $\mathbf{m}\in\mathbb{R}^{N_a}$ is concatenated to the input so that the models can distinguish missing channels from true zero-valued measurements.

To concentrate learning on the pre-onset region and avoid low-information windows far from bifurcation, the window end index $k$ is sampled from   $[\max(L, k_{\mathrm{on}}-B),\,k_{\mathrm{on}} - 1]$, where $B$ is a fixed pre-onset buffer defined such that the maximum time away from the onset of any example is $2~\mathrm{s}$. This upper bound was chosen to place the regression task in the range of pressure-based thermoacoustic forecasting horizons reported in prior work, including 500 ms pressure-amplitude forecasting \cite{sengupta2021forecasting} and sub-second to 1 s onset-probability prediction \cite{mccartney}. This choice gives a comparatively broad pre-onset support for continuous remaining-time estimation while keeping the target close enough to onset for finite pressure windows to retain predictive information.

Sensor signals are standardized on a per-sensor basis using only samples available up to the end of each window, thereby avoiding leakage from future time steps. A random circular shift of the sensor locations is then applied to each training example to enforce rotational invariance in the annulus, and sensors are randomly masked to quantify performance under progressive sensor deprivation. Because no modal-state labels are provided, the resulting predictors are mode-agnostic by construction, which is   necessary   for application to the multi-modal experimental ramps described in Section~\ref{subsec:exp_zero_shot}.

\subsection{Sequential model  architectures}\label{subsec:models_arch} \addvspace{10pt}

We consider two causal sequence models for time-to-onset regression: a transformer and a unidirectional LSTM network. Both architectures are evaluated under a common training and validation protocol using the same input representation described in Section~\ref{subsec:target_and_windows}. In both cases, the objective is to map a windowed pressure-signal input to a scalar prediction of the logarithm of the remaining time to instability onset.

The transformer processes the masked multi-sensor sequence using a learnable positional encoding followed by a stack of causal self-attention layers. A learnable positional encoding is used instead of   sinusoidal encoding because the fixed-length window setting does not require generalization to unseen sequence lengths, so the positional representation can adapt to the task-specific temporal structure; both approaches have been reported to yield comparable performance in the original transformer study~\cite{vaswani2017attention}.

\begin{figure}[htb]
\centering
\includegraphics[width=0.70\columnwidth]{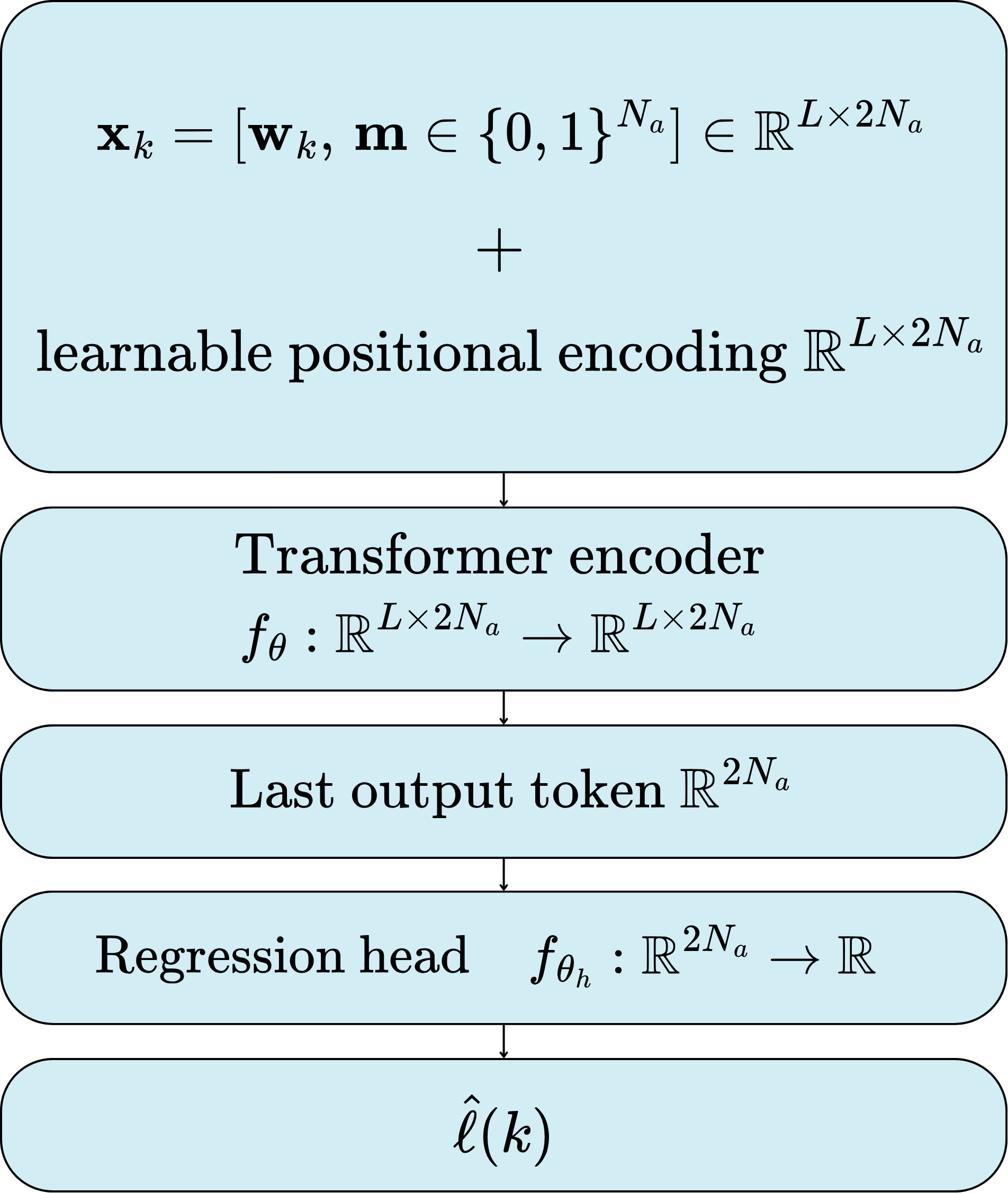}
\vspace{4pt}
\caption{\footnotesize Architecture of the transformer regression model used to predict the $\log$ time-to-onset from a window of multi-sensor pressure data.}
\label{fig:model_architecture}
\end{figure}

An upper-triangular attention mask enforces temporal causality by preventing access to future time steps within the input window. The hidden state at the final time index is used as a summary representation and   passed to a regression head that outputs the predicted log lead time $\hat{\ell}(k)$. The architecture is illustrated in Fig.~\ref{fig:model_architecture}.

The LSTM uses the same input representation and regression target, but replaces the attention stack with a unidirectional recurrent architecture. As for the transformer, the final hidden state is passed to a regression head that outputs $\hat{\ell}(k)$. Neither model uses information preceding the fixed input window. This   design keeps the comparison controlled and training tractable: a stateful LSTM would require hidden states to be propagated or recomputed from earlier parts of each ramp, while memory-augmented transformer variants would require cached attention states. Apart from the learning-rate scheduler, the LSTM follows the same training and evaluation protocol as the transformer.

Both models are trained to minimize the mean squared error between predicted and target log lead times,
\begin{equation}
\mathcal{L}=\frac{1}{|\mathcal{B}|}\sum_{(\mathbf{x}_k,\ell(k))\in\mathcal{B}}
\bigl(\hat{\ell}(k)-\ell(k)\bigr)^2,
\label{eq:mse_loss_seq}
\end{equation}
where $\mathcal{B}$ denotes a mini-batch. Optimization is performed using AdamW and gradient clipping.  Hyperparameters for both models were tuned with Optuna~\cite{akiba2019optuna} on a validation split of synthetic trajectories (full tables are reported in the supplementary material).

The input sequence length $L$ is chosen based on the average dominant acoustic mode frequency of the generated signals, approximately  $750$ Hz, corresponding to windows of $220$ dominant-mode cycles ($\approx 0.293~\mathrm{s}$ or 1500 steps). A transformer-only sensitivity analysis over $L$ using a fixed training seed (reported in Appendix~\ref{subsec:sens_stud}) shows that $L=1125$ and $L=1875$ remain close to the baseline performance, whereas the shorter $L=250$ window substantially degrades prediction accuracy.

The value $750$ Hz was selected a priori as a representative dominant acoustic frequency for the synthetic annular-combustor setup, based on prior annular-combustor studies showing strong unstable or resonant behavior in this frequency range. It was not chosen to deliberately match the experimental validation dataset.

\subsection{Feature-based  baseline\label{subsec:ml_base}} \addvspace{10pt}

Because feature-based models are commonly used in TAI early-warning and prediction studies~\cite{xgboost_TAI, reccurence, LEE2022110517, baba, Fu}, we include XGBoost as a handcrafted-feature baseline for comparison with the two raw-window sequence models. XGBoost is a gradient-boosted decision-tree method that is well suited to tabular inputs and is often competitive on structured feature sets \cite{xgboost_paper, NEURIPS2022_0378c769}.

Unlike the transformer and LSTM models, which operate directly on raw pressure windows, the XGBoost baseline is trained on four handcrafted features extracted from $1~\mathrm{s}$ envelope segments: the variance, lag-5 autocorrelation, and kurtosis of the  reconstructed first azimuthal-mode amplitude envelope, together with a mode-1 energy-fraction feature computed from the three-sensor azimuthal decomposition to match the experimental setup. These features were selected to capture known pre-onset statistical precursors, including  increasing fluctuation level, critical slowing down (lag-5 autocorrelation), and modal energy redistribution. The behavior of these envelope-based precursor quantities in the ROM-generated trajectories is summarized in Appendix~\ref{subsec:appendix_env_anal}. XGBoost hyperparameters were  tuned with Optuna under the same synthetic validation protocol as the sequence models. Input features were  standardized causally.

\subsection{Training and evaluation protocol\label{subsec:train_eval_protocol}} \addvspace{10pt}

All predictive models were trained exclusively on synthetic trajectories generated by the reduced-order model. The full synthetic dataset was partitioned into $744$ training trajectories, $259$ validation trajectories, and $100$ held-out test trajectories. For the two sequence models, hyperparameter optimization was first performed with Optuna on a reduced subset of $200$ trajectories drawn from the training partition, split into $100$ trajectories for training and $100$ for validation. After hyperparameter selection, the final models were trained on the full training split and selected according to the best validation mean absolute error (MAE) on the logarithm of the time-to-onset. Training examples were uniformly sampled from admissible input windows.

Validation on synthetic data was performed on held-out trajectories distinct from those used for training and hyperparameter tuning. For all models, performance was assessed over examples sampled every $7$ time steps and grouped into lead-time bins of width $80$ time steps, spanning the full   prediction horizon. In addition to the sequence models and XGBoost, we also report a log-mean prior baseline. This reference predictor is the constant value that minimizes squared error in log time-to-onset over a uniformly sampled $2~\mathrm{s}$ prediction interval  and therefore provides a natural input-independent baseline under the same target transformation. Improvements over this baseline indicate that the pressure-dependent models extract exploitable information from the pressure windows beyond this target-distribution prior.

The zero-shot evaluation described in Section~\ref{subsec:exp_zero_shot} was then carried out without fine-tuning, recalibration, or domain adaptation on the experimental dataset. To ensure consistency with the synthetic preprocessing, the experimental signals were also decimated from $51.2~\mathrm{kHz}$ to $5.12~\mathrm{kHz}$ using the same zero-phase FIR procedure, and each sensor channel was standardized using the same method as in training. The three measured signals were mapped to their corresponding azimuthal locations in the fixed $12$-position input array. The same validation sampling procedure described for the synthetic case was also applied. The same zero-shot protocol was applied to the transformer, the LSTM, and the XGBoost baseline.

To assess robustness, we trained each model with 10 different seeds affecting weight initialization and training-example sampling.
For all reported comparisons, the primary error metric is the mean absolute error in physical time units. We also report the signed prediction error as a function of the true time-to-onset in order to assess systematic under- or over-prediction across the pre-onset range. The uncertainty bands in the figures and the tables were obtained using a Poisson bootstrap with independent resampling over seeds and trajectories. To assess the transformer--LSTM MAE difference across the 13 experimental runs, we computed per-run MAE values averaged over the 10 training seeds for each model and applied an exact paired sign-flip test to the resulting 13 run-level differences. To characterize the performance advantage of one model over the other as a function of lead time, we estimated the mean paired MAE difference together with its confidence interval over the full lead-time horizon ($[0,2]$~s) and over three subintervals, $[0, 0.67]$, $(0.67, 1.33]$, and $(1.33, 2.00]$, using the same Poisson-bootstrap protocol. Additional robustness studies on the onset-label parameters and input window length are summarized in the Appendix.

\section{Results and discussion\label{sec:results}} \addvspace{10pt}
\subsection{In-domain performance on synthetic trajectories\label{subsec:synth_perf}}\addvspace{10pt}

\begin{figure}[htb]
\centering
\begin{overpic}[width=\columnwidth]{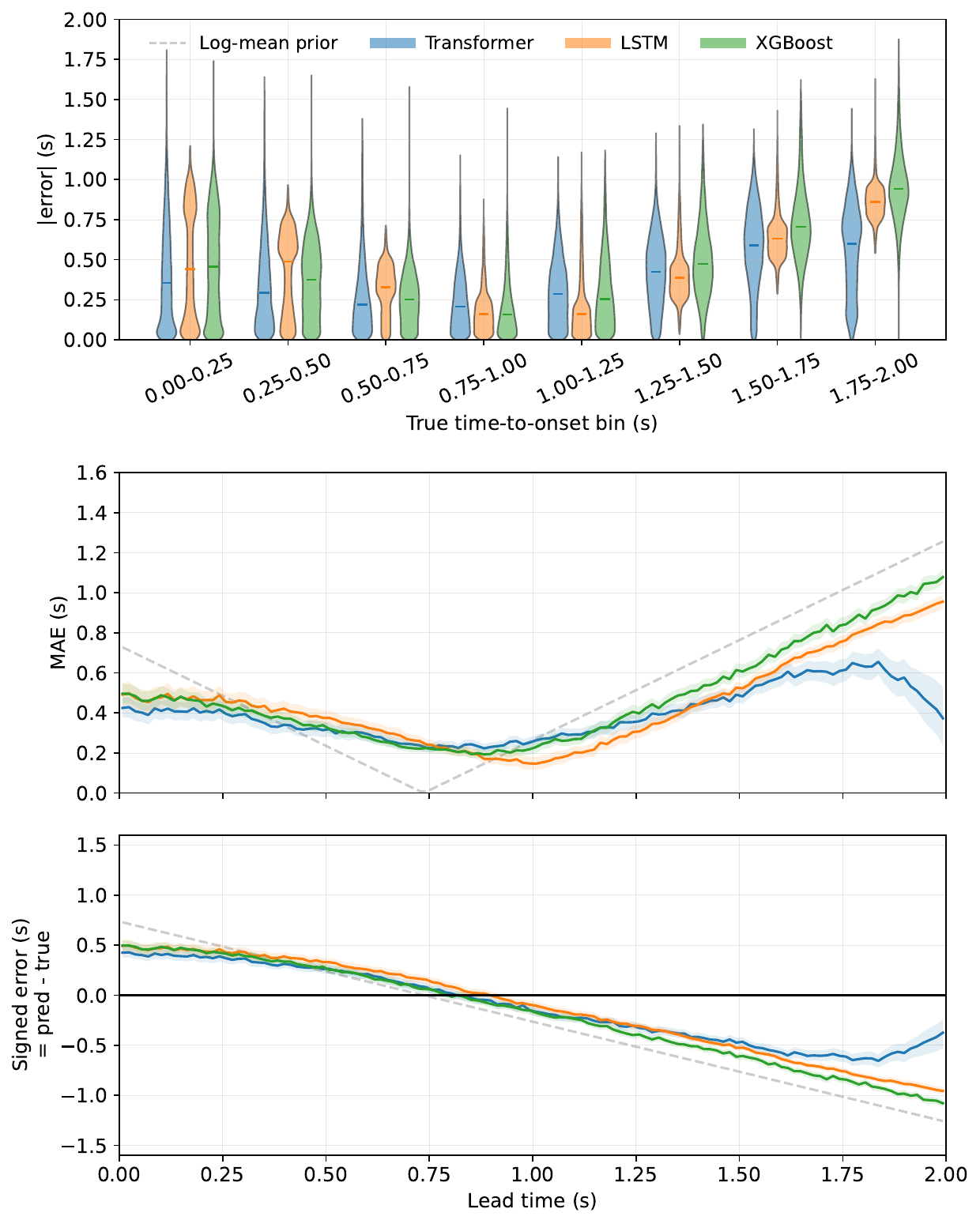}
  \put(10,93){\scriptsize\bfseries (a)}
  \put(10,59){\scriptsize\bfseries (b)}
  \put(10,29){\scriptsize\bfseries (c)}
\end{overpic}
\caption{\footnotesize Predictive performance on held-out synthetic trajectories: \textbf{(a)} Violin plot of absolute error over lead-time bins, \textbf{(b)} MAE vs lead time, \textbf{(c)} Signed error $\hat{y}(k) - y(k)$.}
\label{fig:stacked_pred_power_synth}
\end{figure}

We first assess the predictive performance of the three models on held-out synthetic trajectories generated by the reduced-order model, as shown in Fig.~\ref{fig:stacked_pred_power_synth}.
On this synthetic test set, the transformer achieves the lowest aggregate mean absolute error,   $0.367~\mathrm{s}$, compared with $0.408~\mathrm{s}$ for the LSTM and $0.440~\mathrm{s}$ for XGBoost.

All three learned models outperform the log-mean prior baseline over most of the $2~\mathrm{s}$ pre-onset interval, showing that they capture non-trivial structure in the synthetic trajectories rather than  collapsing to the average target value. At the same time, the lead-time dependence of the error shows that lower MAE in the middle of the interval should not be interpreted by itself as stronger temporal inference. Because all models are biased toward central lead times to varying degrees, the smallest errors also occur in the central bins. This pattern is most visible for the LSTM, whose bin-wise error distributions are the most concentrated. The transformer has a larger error spread in most bins, indicating greater uncertainty, but it also degrades more slowly away from the central lead-time range and is the only model that correctly predicts a significant proportion of synthetic examples beyond $1.5~\mathrm{s}$. XGBoost gives worse average performance than the two sequence models across most lead-time bins, while retaining an error spread closer to the transformer than to the more concentrated LSTM.

The signed-error curves in Fig.~\ref{fig:stacked_pred_power_synth} show a pattern of regression toward central lead times for all three models. Close to onset, predicted lead times tend to be overestimated, whereas farther from onset they are increasingly underestimated. This trend is also present, by construction, in the log-mean prior baseline and indicates that part of the forecasting difficulty lies in preserving discrimination across the full lead-time range under a compressed log-target formulation. The learned models nevertheless depart substantially from the prior baseline, confirming that they exploit informative temporal structure in the synthetic pressure signals. The transformer-specific reduction in MAE in the farthest synthetic bins suggests that the earliest pre-onset windows may contain a recognizable baseline-like regime, possibly induced from causal standardization. %

\subsection{Zero-shot transfer to experimental ramp trajectories\label{subsec:exp_transfer}}\addvspace{10pt}

\begin{figure}[htb]
\centering
\begin{overpic}[width=\columnwidth]{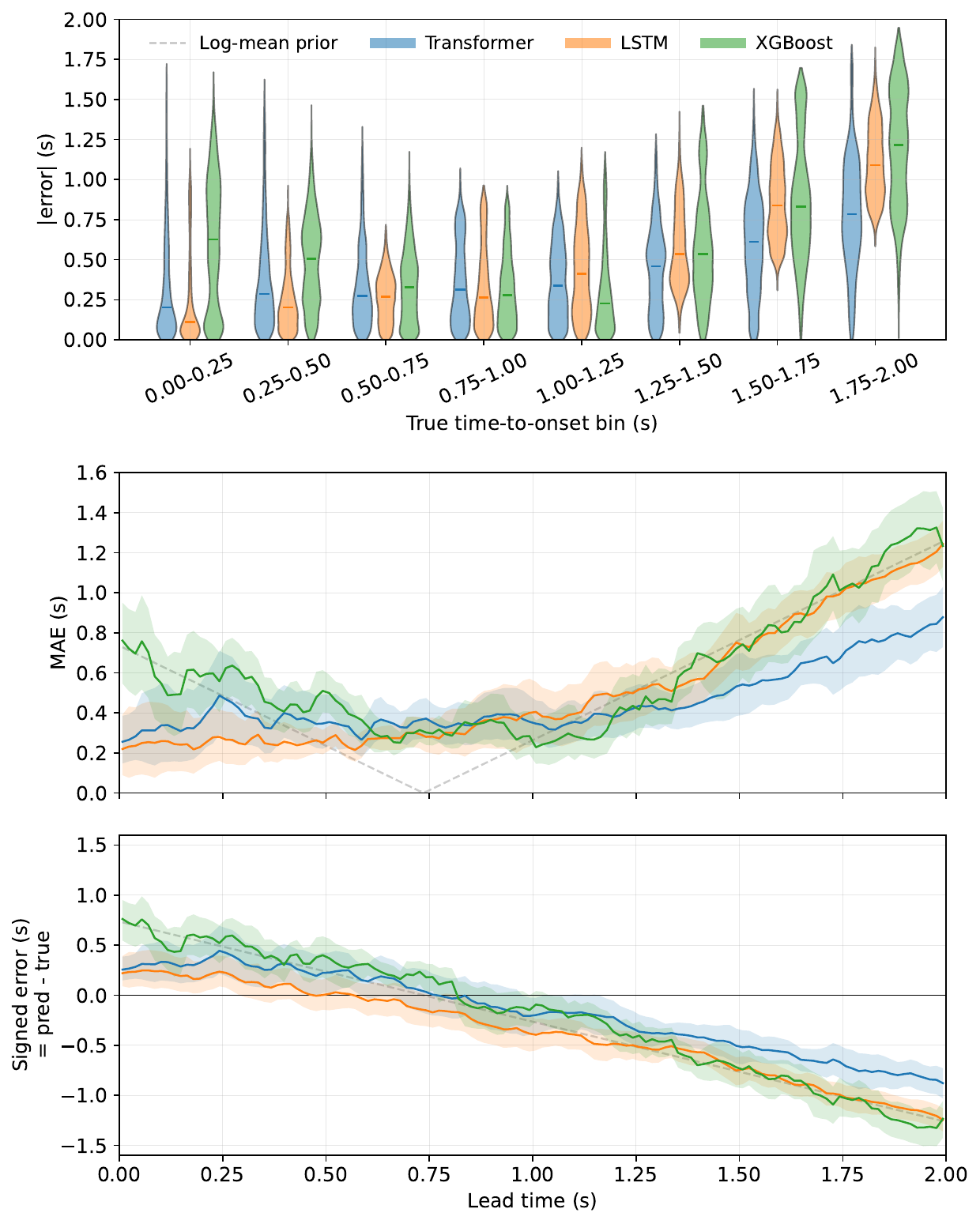}
  \put(10,93){\scriptsize\bfseries (a)}
  \put(10,59){\scriptsize\bfseries (b)}
  \put(10,29){\scriptsize\bfseries (c)}
\end{overpic}
\caption{\footnotesize Predictive performance on experimental trajectories: \textbf{(a)} Violin plot of absolute error over lead-time bins, \textbf{(b)} MAE vs lead time, \textbf{(c)} Signed error $\hat{y}(k) - y(k)$.}
\label{fig:stacked_pred_power_exp}
\end{figure}

We next evaluate zero-shot transfer to the experimental ramp trajectories. Figure~\ref{fig:stacked_pred_power_exp} summarizes the absolute and signed prediction errors together with the corresponding prediction distributions. The aggregate MAE ranking remains the same as in the synthetic case, with the transformer achieving the lowest mean absolute error, 0.453 s ($+23\%$ compared to the synthetic case), compared with 0.512 s ($+25\%$) for the LSTM and 0.592 s for XGBoost ($+35\%$).

To quantify the transformer--LSTM comparison more directly, Table~\ref{tab:exp_lstm_tr_diff} reports the MAE difference, defined as $\Delta=\mathrm{MAE}_{\mathrm{LSTM}}-\mathrm{MAE}_{\mathrm{TR}}$. Over the full 0--2~s interval, the mean paired difference is $+0.059$~s in favor of the transformer, with a bootstrap 95\% confidence interval of $[-0.025,\,+0.148]$~s. An exact paired sign-flip test on the seed-averaged run-level MAE differences across the 13 ramps yields a one-sided $p=0.015$, and the transformer achieves lower MAE on 9 of the 13 experimental ramps. Taken together, these results support an overall transfer advantage for the transformer, although the magnitude of the full-horizon improvement remains uncertain because the confidence interval includes zero and the number of experimental trajectories is limited.
\begin{table}[htb]
\centering
\scriptsize
\setlength{\tabcolsep}{1.5pt}
\begin{tabular*}{\columnwidth}{@{\extracolsep{\fill}}lcc@{}}
\toprule
Range [s] & $\Delta$ [s] & 95\% CI \\
\midrule
0--2.0       & $+0.059$ & $[-0.025,\,+0.148]$ \\
0--0.667     & $-0.099$ & $[-0.225,\,+0.027]$ \\
0.667--1.333 & $+0.023$ & $[-0.102,\,+0.150]$ \\
1.333--2.0   & $+0.253$ & $[+0.120,\,+0.387]$ \\
\bottomrule
\end{tabular*}
\vspace{3pt}
\caption{Experimental run-level comparison between LSTM and transformer. The reported difference is $\Delta=\mathrm{MAE}_{\mathrm{LSTM}}-\mathrm{MAE}_{\mathrm{TR}}$, so positive values favor the transformer.}
\label{tab:exp_lstm_tr_diff}
\end{table}

The aggregate results, however, hide the strong dependence on lead time. As shown in Table~\ref{tab:exp_lstm_tr_diff}, in the near-onset range 0--0.667~s, the LSTM is better in terms of the mean difference, with $\Delta=-0.099$~s, but the corresponding bootstrap interval still overlaps zero. In the intermediate range 0.667--1.333~s, the difference becomes small, with $\Delta=+0.023$~s, indicating a performance tie. By contrast, in the farthest range 1.333--2.0~s, the transformer substantially outperforms the LSTM, with $\Delta=+0.253$~s and a positive, non-zero-overlapping bootstrap interval. Moreover, the transformer achieves a lower MAE on all 13 ramps in this long-lead regime. The transformer's overall experimental-transfer advantage is therefore driven  by the far-lead portion of the prediction horizon rather than by the regime immediately preceding onset, where the LSTM shows smaller aggregate degradation. This indicates that the near-onset degradation observed for the transformer and XGBoost in Fig.~\ref{fig:stacked_pred_power_exp}$~{(b)}$ is not solely a consequence of regression toward central lead times. Although this prediction regime is favored by the log-MSE objective under a noisy pressure-window--lead-time mapping, the absence of the same degradation for the LSTM shows that model-dependent bias also contributes.
\begin{table}[htb]
\centering
\scriptsize
\setlength{\tabcolsep}{3pt}
\begin{tabular*}{\columnwidth}{@{\extracolsep{\fill}}llcc@{}}
\toprule
Ramp [s] & Model & MAE [s] & 95\% CI [s] \\
\midrule
\multirow{3}{*}{5}
   & Transformer & $0.509$ & $[0.429,\,0.593]$ \\
   & LSTM        & $0.466$ & $[0.398,\,0.532]$ \\
   & XGBoost     & $0.568$ & $[0.540,\,0.611]$ \\
\midrule
\multirow{3}{*}{20}
   & Transformer & $0.378$ & $[0.338,\,0.418]$ \\
   & LSTM        & $0.506$ & $[0.443,\,0.567]$ \\
   & XGBoost     & $0.567$ & $[0.517,\,0.634]$ \\
\midrule
\multirow{3}{*}{60}
   & Transformer & $0.469$ & $[0.390,\,0.560]$ \\
   & LSTM        & $0.554$ & $[0.420,\,0.719]$ \\
   & XGBoost     & $0.636$ & $[0.555,\,0.759]$ \\
\bottomrule
\end{tabular*}
\vspace{3pt}
\caption{Experimental MAE grouped by ramp duration.}
\label{tab:exp_mae_by_ramp_duration}
\end{table}

Consistent with this lead-time-dependent behavior, the ramp-duration grouping in Table~\ref{tab:exp_mae_by_ramp_duration}   shows that the LSTM achieves the lowest MAE for the fastest 5~s ramps, while the transformer achieves the lowest MAE for the 20~s and 60~s ramps.

\subsection{Prediction distributions and regression toward central lead times\label{subsec:pred_distr}}\addvspace{10pt}

\begin{figure}[htbp!]
\centering
\begin{overpic}[width=\columnwidth]{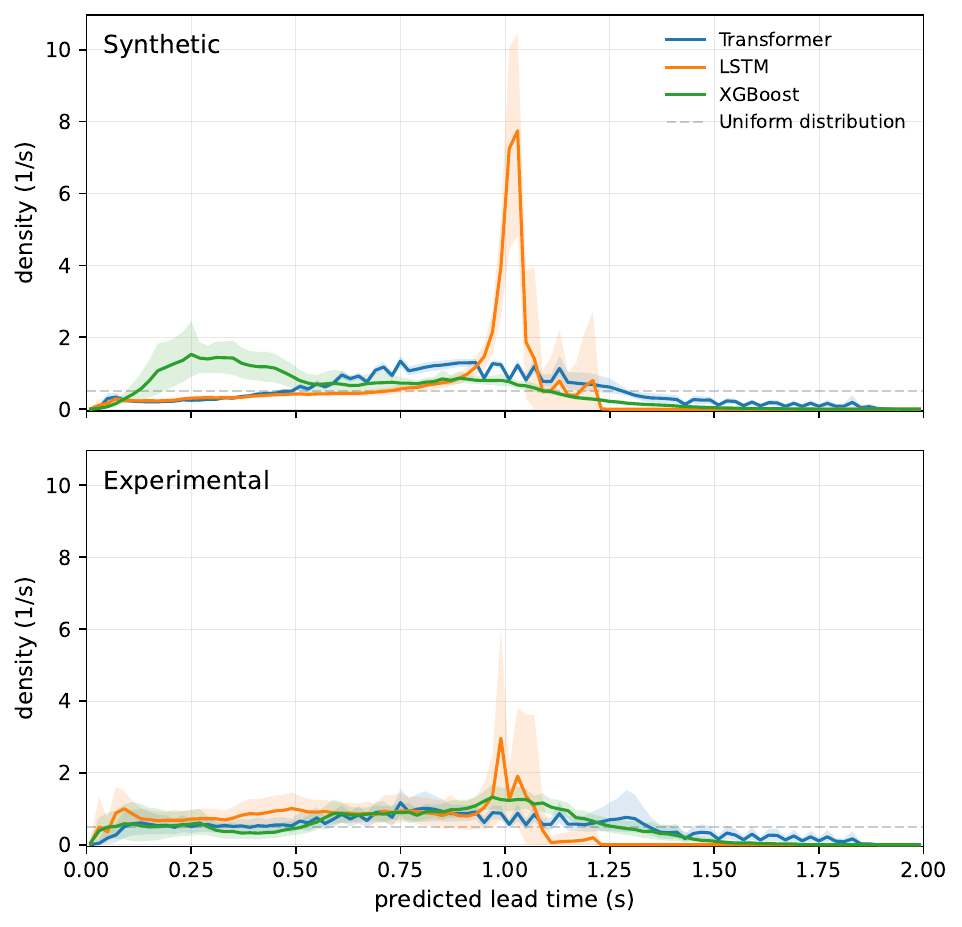}
\end{overpic}
\caption{\footnotesize Distribution of predicted lead times on synthetic and experimental datasets.}
\label{fig:pred_distr_models}
\end{figure}

Fig.~\ref{fig:pred_distr_models} shows the distribution of predicted lead times over the full $0$--$2~\mathrm{s}$ evaluation interval. Because the evaluation windows are sampled uniformly over this range, the predicted distributions are informative beyond aggregate MAE: broad support indicates that a model preserves discrimination across the lead-time horizon, whereas strong concentration around intermediate values indicates regression toward an implicit prior.

On the synthetic dataset, the transformer retains the broadest support and is the only model with substantial mass into the far-lead region. The LSTM is much more concentrated around intermediate lead times and rarely predicts beyond about 1.24~s, while XGBoost remains non-trivial but does not exhibit long-lead-time robustness. This is consistent with the synthetic error curves: lower error near the center of the interval can partly arise because regression toward typical lead times is rewarded there.

The experimental distributions reveal a different behavior. All three models become less concentrated than in the synthetic case, and the transformer again maintains the widest support, with predictions extending to approximately 1.87~s. The LSTM shifts more mass toward shorter lead times than on synthetic data, while XGBoost is comparatively less compressed.

This broadening in the experimental setting shows that transfer does not occur through collapse onto a narrow set of predictions. Instead, the models remain sensitive to a broad range of experimental precursor states, but the mapping learned from synthetic trajectories assigns these states to lead times less accurately than in the synthetic setting. This suggests that similar pre-onset signal structures are present in both datasets, but that they may occur at different distances from onset in the experimental ramps.

The transformer--LSTM comparison is consistent with a bias--variance tradeoff. The LSTM is more concentrated and favorable closer to onset, but this sharper behavior is accompanied by stronger regression toward shorter and intermediate lead times. The transformer, by contrast, preserves broader prediction support while reducing regression toward central lead times and maintaining more support at longer lead times.

Overall, Fig.~\ref{fig:pred_distr_models} suggests that the transformer's main transfer advantage does not stem from sharper localization near onset, but from better preservation of lead-time discrimination. A plausible architectural explanation is that causal self-attention provides direct access from the prediction token to all earlier lags in the input window through an $\mathcal{O}(1)$ path length, whereas recurrent information in the LSTM must propagate through $\mathcal{O}(n)$ sequential transitions. We interpret the observed differences as consistent with, though not direct proof of, an advantage of attention-based long-range aggregation.

\subsection{Effect of sensor availability on transfer performance\label{subsec:sensor_transfer}}\addvspace{10pt}
We finally examine how zero-shot transfer changes as the number of available pressure sensors is reduced from three to one. This constitutes a robustness study rather than an unseen missing-sensor scenario, since the transformer was trained with a variable number of active channels. The objective is therefore to assess how reduced spatial coverage affects the inferred time-to-onset mapping.

\begin{figure}[htbp!]
\centering
\begin{overpic}[width=\columnwidth]{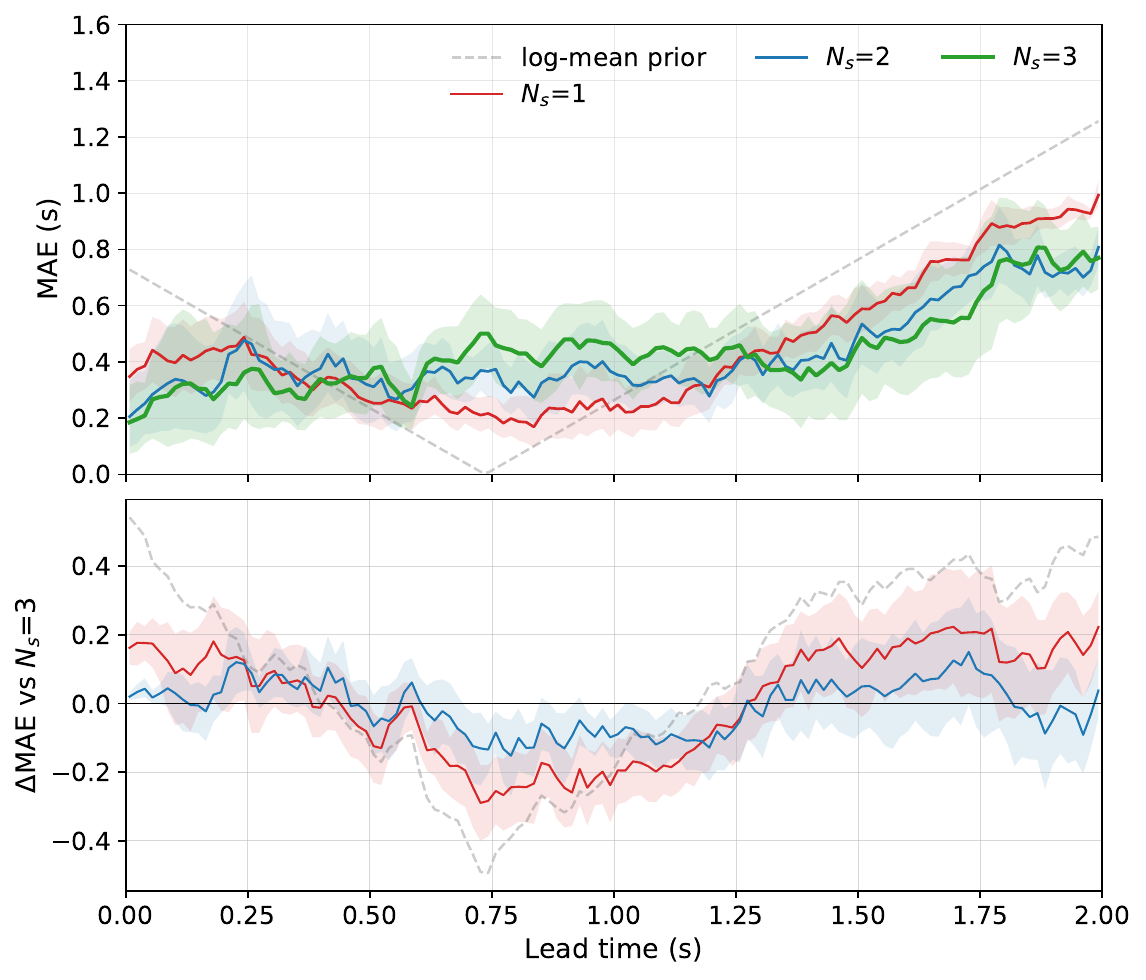}
  \put(12,80){\scriptsize\bfseries (a)}
  \put(13,38){\scriptsize\bfseries (b)}
\end{overpic}
\caption{\footnotesize \textbf{(a)} MAE as a function of lead time for the transformer model with $N_s = 1, 2, 3$ on experimental trajectories; \textbf{(b)} MAE difference relative to the $N_s = 3$ case.}
\label{fig:MAE_sens_exp}
\end{figure}

Fig.~\ref{fig:MAE_sens_exp} shows that the effect of sensor reduction is strongly lead-time-dependent. On the experimental data, using a single sensor produces the clearest overall degradation, whereas the difference between the two- and three-sensor configurations is more nuanced and non-monotonic across bins. The benefit of the three-sensor setting is most apparent at longer lead times and is not uniform across all experimental ramps, as reflected by Poisson-bootstrap intervals that show lower MAE   in those ranges. By contrast, the one-sensor setting often has narrower bootstrap intervals; this should not be interpreted as greater fidelity, but rather as more uniform shrinkage caused by  reduced spatial coverage removing information needed for trajectory-specific lead-time discrimination.

\begin{figure}[htbp!]
\centering
\begin{overpic}[width=\columnwidth]{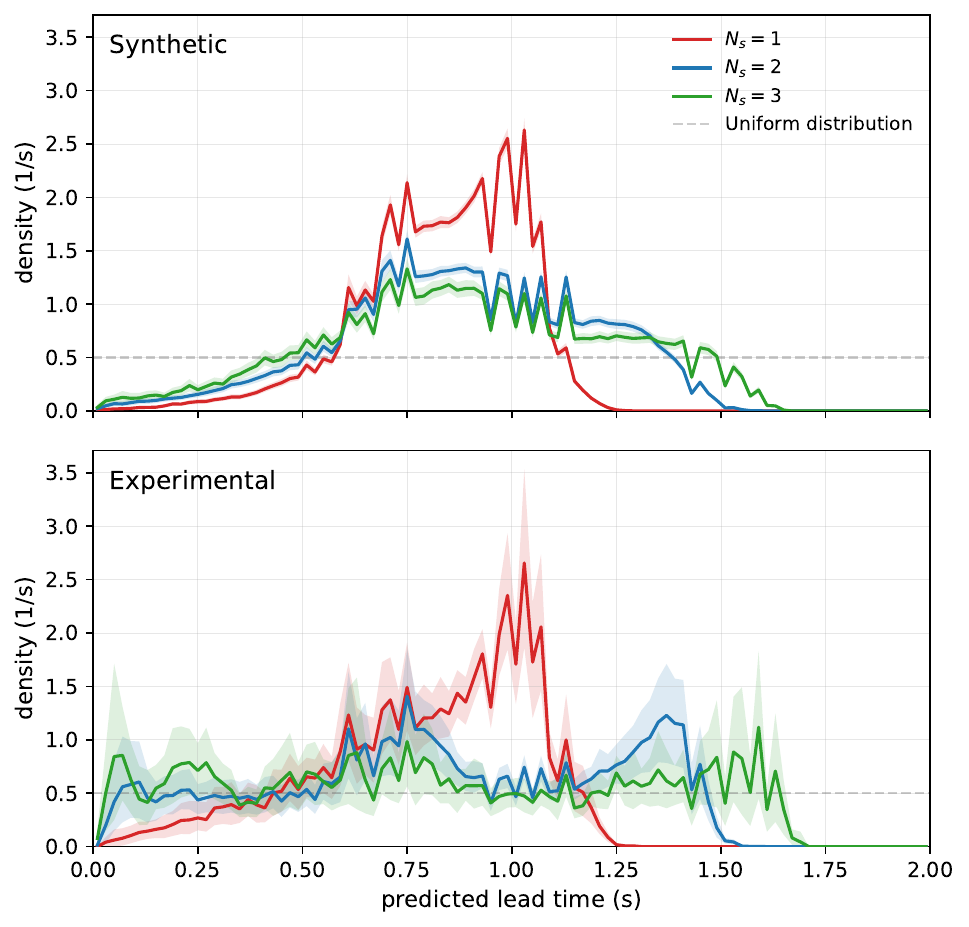}
\end{overpic}
\caption{\footnotesize Transformer prediction distributions depending on the number of input sensor channels for $N_s = 1, 2, 3$ on synthetic and experimental data.}
\label{fig:distr_sens}
\end{figure}

These local MAE differences might suggest that reduced sensing occasionally improves performance, but this interpretation is misleading: lower bin-wise MAE with fewer sensors can arise from stronger shrinkage toward central lead times rather than from more accurate temporal localization.
This point is clarified   in Fig.~\ref{fig:distr_sens}. As spatial coverage decreases, the   distribution contracts toward intermediate lead times, indicating stronger regression toward the implicit training-distribution prior. The three-sensor configuration preserves the broadest distribution support and therefore the strongest discrimination across the pre-onset interval. Reduced sensing can still produce competitive errors in selected bins, but it does so partly by narrowing the range of predictions rather than by improving lead-time discrimination.

\section{Conclusion}\addvspace{10pt}

This work formulates TAI forecasting as a continuous time-to-onset regression problem from minimally processed pressure signals.
The results show that sequence models trained only on synthetic trajectories generated by a stochastic annular reduced-order model transfer to experimental ramps, indicating that the synthetic training distribution captures pre-onset structure that generalizes to experimental ramps.

These results support the relevance of lead time as a monitoring variable. Unlike a binary early-warning indicator, the predicted remaining time to onset provides a continuous measure of proximity to instability and can, if needed, be thresholded into discrete alarm levels. Future work will address regression toward central lead times through alternative loss designs or post-hoc output calibration, while also pursuing model interpretability and broader experimental validation.

\acknowledgement{CRediT authorship contribution statement}\addvspace{10pt}

{\bf Géraud Ponchet de Langlade:} Conceptualization, Methodology, Software, Formal analysis, Visualization, Writing - original draft. {\bf Mustafa A. Mohamad:} Conceptualization, Methodology, Supervision, Writing – review \& editing, Funding acquisition.

\acknowledgement{Declaration of competing interest} \addvspace{10pt}

The authors declare that they have no known competing financial interests or personal relationships that could have appeared to influence the work reported in this paper.

\acknowledgement{Acknowledgments} \addvspace{10pt}

The authors acknowledge financial support from Alberta Innovates and the Natural Sciences and Engineering Research Council of Canada (NSERC). The authors also greatly thank Thomas Indlekofer and the Turbulent Combustion Laboratory at NTNU for providing the experimental dataset from~\cite{INDLEKOFER2021284}.

\appendix
\section{Appendix \label{sec:appendix}} \addvspace{10pt}

\subsection{Sensitivity studies \label{subsec:sens_stud}}
To assess robustness, we performed two sensitivity studies in addition to training each model with 10 random seeds.

For synthetic and experimental ramps, the onsets are detected automatically using the max-amplitude threshold-and-persistence method described in Section~\ref{subsec:onset_definition}. Because the training target is defined relative to this onset time, the label would be sensitive to the onset definition if small changes in the threshold fraction or persistence length produced large shifts in $t_{\mathrm{on}}$. We therefore recomputed the detected onsets after perturbing the relative pressure-amplitude threshold $\alpha$ and the persistence window length $N_{\mathrm{pers}}$, and measured the absolute shift relative to the baseline definition.

\begin{table}[htb]
\centering
\scriptsize
\setlength{\tabcolsep}{3pt}
\begin{tabular*}{\columnwidth}{@{\extracolsep{\fill}}llcc@{}}
\toprule
Dataset & Perturbation & Valid/Failed & Mean $|\Delta t|$ [s] \\
\midrule
\multirow{4}{*}{Exp.}
   & $\alpha=0.02$ & 13/0 & $0.0003 \pm 0.0004$ \\
   & $\alpha=0.06$ & 13/0 & $0.0008 \pm 0.0018$ \\
   & $N_{\mathrm{pers}}=2000$ & 13/0 & $0.0002 \pm 0.0002$ \\
   & $N_{\mathrm{pers}}=8000$ & 13/0 & $0.0003 \pm 0.0004$ \\
\midrule
\multirow{4}{*}{Synth.}
   & $\alpha=0.02$ & 1091/29 & $0.0004 \pm 0.0007$ \\
   & $\alpha=0.06$ & 1120/0 & $0.0008 \pm 0.0082$ \\
   & $N_{\mathrm{pers}}=2000$ & 1111/9 & $0.0015 \pm 0.0081$ \\
   & $N_{\mathrm{pers}}=8000$ & 822/298 & $0.0004 \pm 0.0005$ \\
\bottomrule
\end{tabular*}
\vspace{3pt}
\caption{Sensitivity of the detected onset time to perturbations of the onset-detection parameters. Shifts are computed relative to the baseline onset definition: $\alpha = 0.03$ and $N_{\mathrm{pers}}=4000$ ($\approx 0.78$~s). Under the baseline definition, the detector failed to determine $17$ onsets.}
\label{tab:onset_sensitivity}
\end{table}

The results of the study reported in Table~\ref{tab:onset_sensitivity} show that the detected onset time is nearly unchanged for all valid experimental ramps and for valid synthetic ramps, with mean shifts on the order of $10^{-4}$--$10^{-3}$~s. The main effect of changing the detection parameters is therefore not a large timing shift, but rather a change in the number of synthetic trajectories for which an onset is successfully identified, especially for $N_{\mathrm{pers}}=8000$. This behavior is expected because synthetic ramps contain   approximately $15000$ time steps on average, so imposing a very long persistence requirement can prevent the signal from remaining continuously above threshold for a sufficient duration to satisfy the onset criterion.

\begin{figure}[htbp!]
\centering
\begin{overpic}[width=\columnwidth]{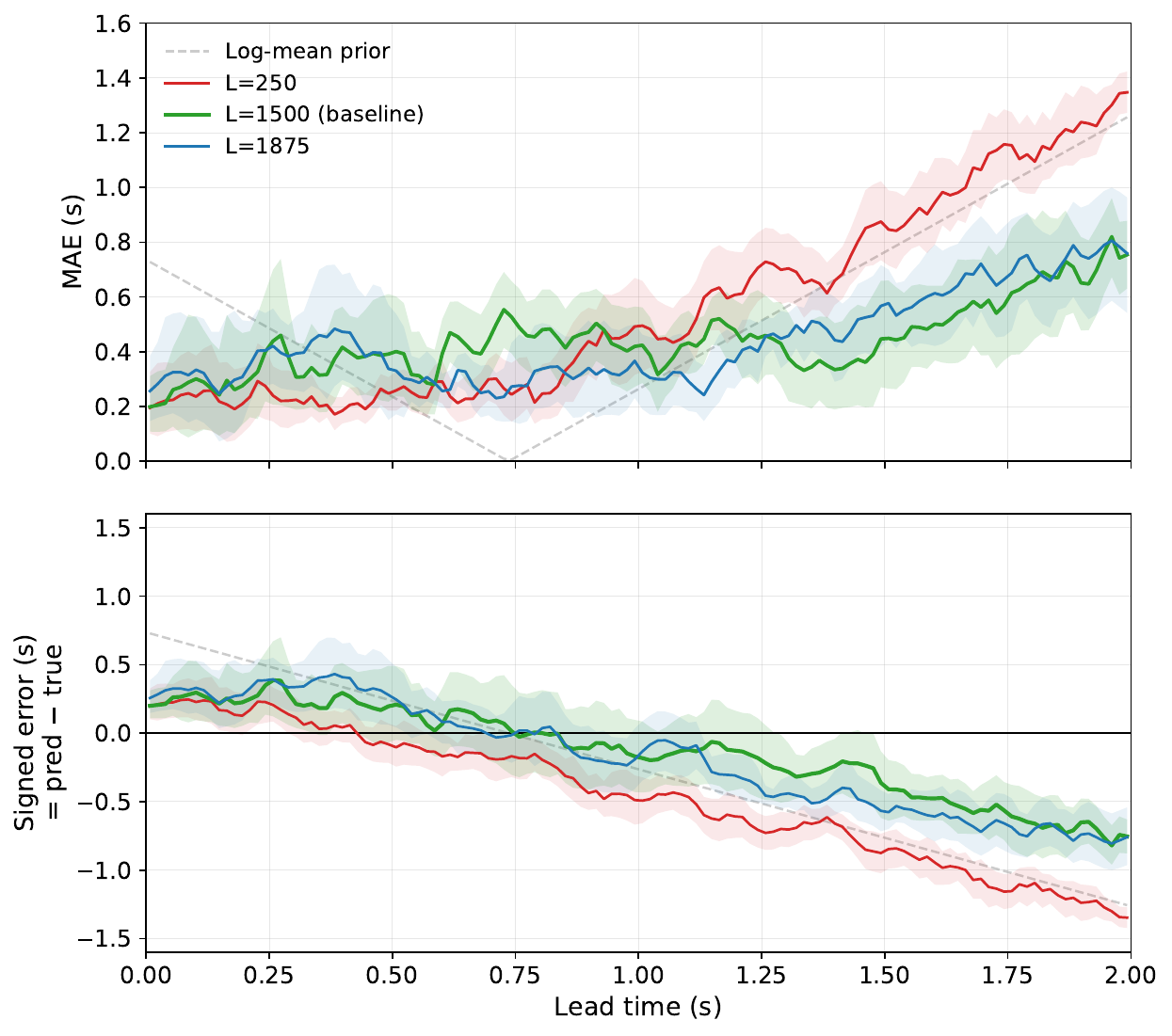}
  \put(92,83){\scriptsize\bfseries (a)}
  \put(92,41){\scriptsize\bfseries (b)}
\end{overpic}
\caption{\footnotesize \textbf{(a)} MAE as a function of lead time for transformer models trained with different input window lengths on experimental trajectories; \textbf{(b)} signed error as a function of lead time for the same models.}
\label{fig:window_L_sens_exp}
\end{figure}

We additionally assessed the sensitivity of the transformer to the input window length $L$ while keeping the rest of the training and evaluation protocol unchanged. On the experimental dataset, the single-seed ($1337$) MAE was $0.567$~s for $L=250$, $0.471$~s for $L=1125$, $0.442$~s for $L=1500$, and $0.440$~s for $L=1875$. Thus, shortening the input window substantially degrades transfer performance, whereas increasing the context beyond the baseline yields only marginal additional improvement. This indicates that the model requires a minimum amount of temporal context to capture informative pre-onset structure. For readability, Fig.~\ref{fig:window_L_sens_exp} shows the representative $L=250$, $L=1500$, and $L=1875$ cases.

\subsection{Slow envelope analysis of ROM-generated dataset \label{subsec:appendix_env_anal}}
This section analyzes the envelope-domain dynamics generated by the ROM. Each trajectory is demodulated using the average dominant frequency over burners. The raw $5.12$ kHz signal is decimated to $160$ Hz, which removes high-frequency noise and yields meaningful estimates of lag autocorrelation.

\begin{figure}[htbp!]
\centering
\begin{overpic}[width=1\columnwidth]{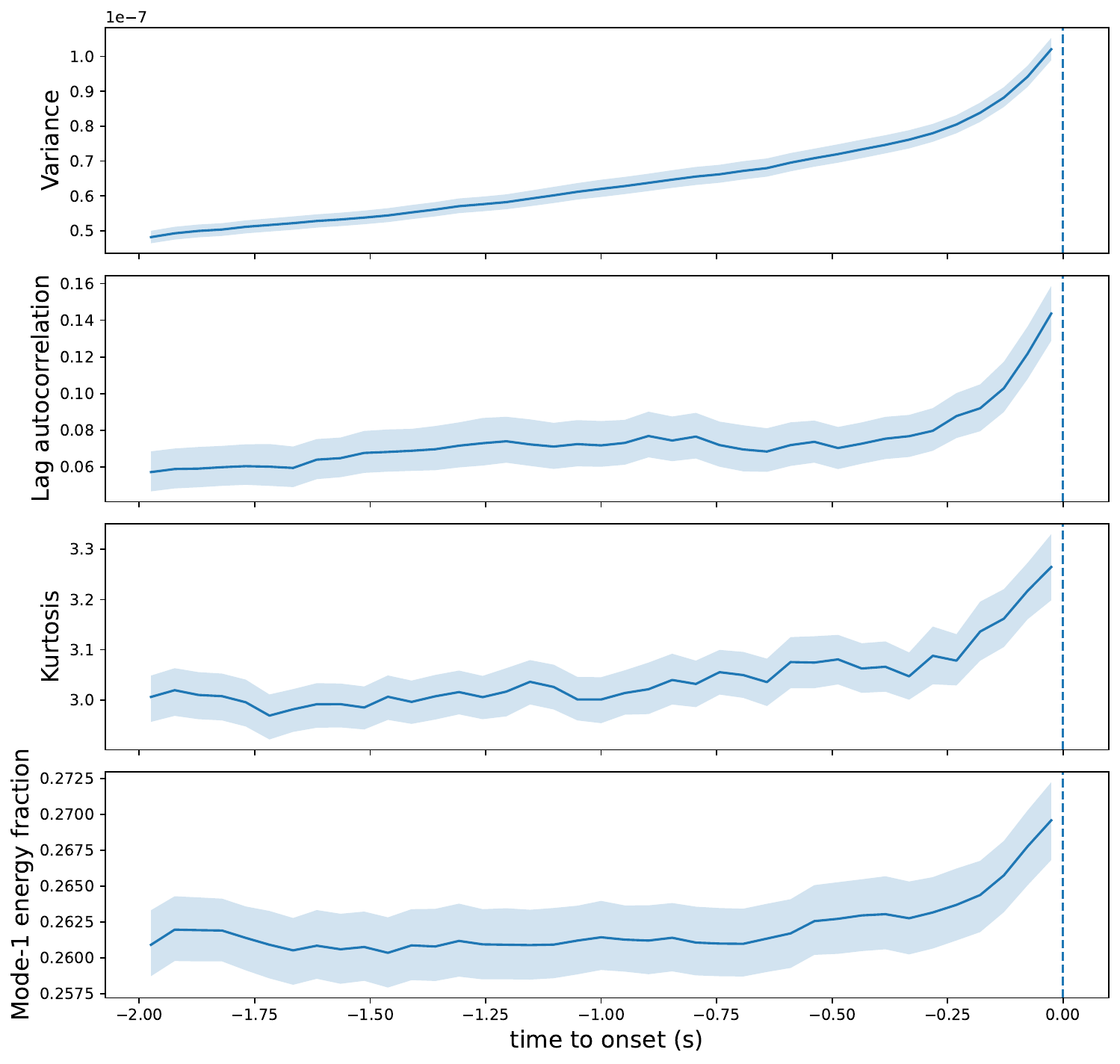}
  \put(10,89){\scriptsize\bfseries (a)}
  \put(10,67){\scriptsize\bfseries (b)}
  \put(10,45){\scriptsize\bfseries (c)}
  \put(10,23){\scriptsize\bfseries (d)}
\end{overpic}

\caption{\footnotesize Envelope-domain precursor statistics as functions of time-to-onset distance: (a) variance, (b) lag-5 autocorrelation, (c) kurtosis, and (d) mode-1 energy fraction.}
\label{fig:envelope_stats_stack}
\end{figure}

Figure~\ref{fig:envelope_stats_stack} shows the evolution of four envelope-domain quantities as functions of time remaining before the detected onset: variance, lag-5 autocorrelation, kurtosis, and the mode-1 energy fraction. These quantities are used as the handcrafted input features for the XGBoost baseline described in Section~\ref{subsec:ml_base}. They are not supplied to the transformer or LSTM models, which operate directly on raw pressure windows. The purpose of this appendix is therefore to document the physical pre-onset structure present in the ROM-generated trajectories, and  to clarify the information content available to the feature-based baseline.

For an envelope sampling rate of $160$ Hz, lag-5 autocorrelation corresponds to a delay of $31.25~\mathrm{ms}$. We use lag-5 rather than lag-1 autocorrelation to reduce sensitivity to short-time smoothing introduced by demodulation, filtering, and downsampling, while maintaining sensitivity to slower recovery dynamics before onset.

The ROM reproduces several qualitative signatures commonly associated with the approach to thermoacoustic instability. The envelope variance increases as onset is approached, indicating growth of the fluctuation level. The lag-5 autocorrelation also increases, consistent with slower recovery dynamics near the transition. These trends provide a physical basis for expecting finite pressure histories to contain partial information about proximity to onset.

The kurtosis and mode-1 energy fraction also increase before onset,  but their interpretation is more dataset-specific. The increasing kurtosis indicates stronger intermittent amplitude excursions. The mode-1 energy fraction becomes most visible only within the final $0.4~\mathrm{s}$ before onset. This trend is consistent with increasing coherent acoustic organization during thermoacoustic transition~\cite{Noiray_Schuermans} and, in annular combustors, with the development of organized azimuthal modal dynamics such as spinning, standing, and mixed states~\cite{INDLEKOFER2021284}.

\footnotesize
\baselineskip 9pt

\clearpage
\thispagestyle{empty}

\onecolumn
\small
\baselineskip 10pt
\setcounter{table}{0}
\renewcommand{\thetable}{S\arabic{table}}
\renewcommand{\theHtable}{S\arabic{table}}
\begin{center}
{\Large\bfseries Supplementary Material\par}
\medskip
{\large\bfseries Deep learning for continuous lead-time prediction of thermoacoustic instabilities in an annular combustor\par}
\medskip
Géraud Ponchet de Langlade and Mustafa A. Mohamad\par
\end{center}
\noindent\rule{\textwidth}{0.5pt}
\par\medskip
\noindent\textbf{Hyperparameters of the Sequence Models}
\par\smallskip
\begin{table}[h]
\centering
\scriptsize
\setlength{\tabcolsep}{5pt}
\renewcommand{\arraystretch}{1.12}

\begin{tabular}{@{}lccc@{}}
\toprule
\textbf{Parameter} & \textbf{Transformer} & \textbf{LSTM} & \textbf{XGBoost} \\
\midrule

$d_{\mathrm{model}}$ / hidden size & 24 & 192 & --- \\
Number of layers & 5 & 2 & --- \\
Attention heads & 3 & --- & --- \\
Feed-forward dimension & 96 & --- & --- \\
Dropout & 0.06 & 0.10 & --- \\
Regression-head dimension & 700 & 192 & --- \\

Optimizer & AdamW & AdamW & --- \\
Learning-rate scheduler & TF & Plateau & --- \\
Learning rate & $1.107$ & $3.23\times10^{-4}$ & $3.0\times10^{-2}$ \\
Weight decay & $8.22\times10^{-4}$ & $5.48\times10^{-4}$ & --- \\
Batch size & 1024 & 256 & --- \\
Gradient clip norm & 2.0 & 1.0 & --- \\

\addlinespace[0.3em]
\multicolumn{4}{@{}l}{\textit{XGBoost-specific hyperparameters}} \\
\midrule

Number of trees & --- & --- & 1200 \\
Maximum tree depth & --- & --- & 4 \\
Minimum child weight & --- & --- & 8 \\
Subsample ratio & --- & --- & 0.8 \\
Column sample / tree & --- & --- & 1.0 \\
L1 regularization ($\alpha$) & --- & --- & 0.0 \\
L2 regularization ($\lambda$) & --- & --- & 2.0 \\

\bottomrule
\end{tabular}
\vspace{5pt}
\caption{Hyperparameters for the transformer, LSTM, and XGBoost models. All values were selected using Optuna.}
\label{tab:hparams}
\end{table}

\end{document}